\pdfoutput=1
\documentclass[11pt]{article}
\newcommand{\method}{Ripple}
\newcommand{\shorttitle}{\method: Post-Training Language Models to Predict Perturbation Responses as Gene Sets}
\usepackage{arxiv_preprint}

\title{\method: Post-Training Language Models to Predict\\Genetic and Chemical Perturbation Responses as Gene Sets}

\author{
  \textbf{Mutian Hong}$^{1,2}$ \\[0.4em]
  \small $^{1}$Westlake University \qquad $^{2}$ShanghaiTech University \\[0.35em]
  \small Code \& Data: \url{https://github.com/Ori-Replication/Ripple}
}
\date{December 2026}

\begin{document}
\maketitle

\begin{abstract}
Virtual cell models aim to simulate how cells change under different contexts and external perturbations. Predicting the effect of a genetic or chemical perturbation is a central task, yet most existing methods fit expression values or classify genes one at a time, which makes it hard to describe the overall response, produce gene-set outputs, and give a readable biological explanation together. We study how perturbation prediction can be posed as a natural-language task for large language models. Given a cell-line context and a CRISPRi target or a drug, the model directly generates the sets of upregulated and downregulated differentially expressed genes (DEGs), and is evaluated on gene-set hits, direction consistency, ranking, and pathway enrichment. Compared with per-gene question answering such as PerturbQA, this formulation needs no separate query for every candidate gene and models the whole cellular response as one set-generation task.

On this basis we post-train Qwen3.5-9B for DEG-set generation in three stages: supervised fine-tuning on relational biological knowledge built from curated databases, supervised fine-tuning on mechanistic reasoning traces for genetic and chemical perturbations, and reinforcement learning with DAPO using a direction-sensitive set reward that favours perturbation-specific genes. Across 3{,}045 test perturbations in 13 cell lines, the resulting model, \method-9B, improves substantially over its supervised starting point and predicts its top-ranked genes as precisely as GPT-6.2-Astra, which wrote its training traces. Under prompt-aligned, budget-matched comparisons against non-LLM baselines, \method-9B outperforms an scVI latent-shift model on genetic top-20 precision and surpasses ridge regression on perturbation-specific SpecF1 whenever both target and cell line are new as well as on unseen-cell-line drug screens, whereas supervised ridge retains higher overall overlap when target or cell-line lookup is available.
\end{abstract}

\section{Introduction}

High-throughput single-cell screens now record how cells respond to thousands of genetic and chemical perturbations~\citep{replogle2022mapping,nadig2025transcriptome,huang2025xatlas,zhang2025tahoe}. A virtual cell built on such data would let researchers screen candidate targets and compounds \emph{in silico} before running an experiment, and would propose a mechanism for each predicted response~\citep{bunne2024how}. Perturbation response prediction is therefore central to the field: given a cell context and a perturbation, predict which genes change and in which direction. Directional errors matter as much as missed genes, because the predicted up- and downregulated gene sets are what downstream pathway enrichment and mechanistic interpretation consume.

Models trained on expression matrices, including single-cell foundation models~\citep{theodoris2023transfer,cui2024scgpt,hao2024large} and dedicated perturbation predictors~\citep{roohani2024predicting,lotfollahi2023cpa,bunne2023cellot,adduri2025state}, learn statistical structure from measured profiles. Their outputs are expression values or embeddings, and their decisions are hard to trace to a target, a pathway, and a downstream gene. Recent benchmarks further show that simple mean or linear predictors often match them, because common metrics reward perturbation-invariant background shifts~\citep{ahlmann2025deep,vinas2025systema}.

Large language models (LLMs) offer a different route. They have read the literature on gene function, pathways, drug mechanisms, and cancer genotypes, can be adapted through prompts, and can state their reasoning in text~\citep{levine2024cell2sentence,rizvi2025scaling,wei2025vcworld,zhang2025cellverse}. PerturbQA~\citep{wu2025perturbqa} showed that perturbation experiments can be posed as language questions, one candidate gene at a time. That format scales linearly with the number of candidates and never asks the model to describe the response as a whole. A general-purpose LLM also has no exposure to the labels of a particular screen: its zero-shot explanations can read plausibly while missing the genes that were measured to change.

\begin{figure*}[t]
    \centering
    \includegraphics[width=\textwidth]{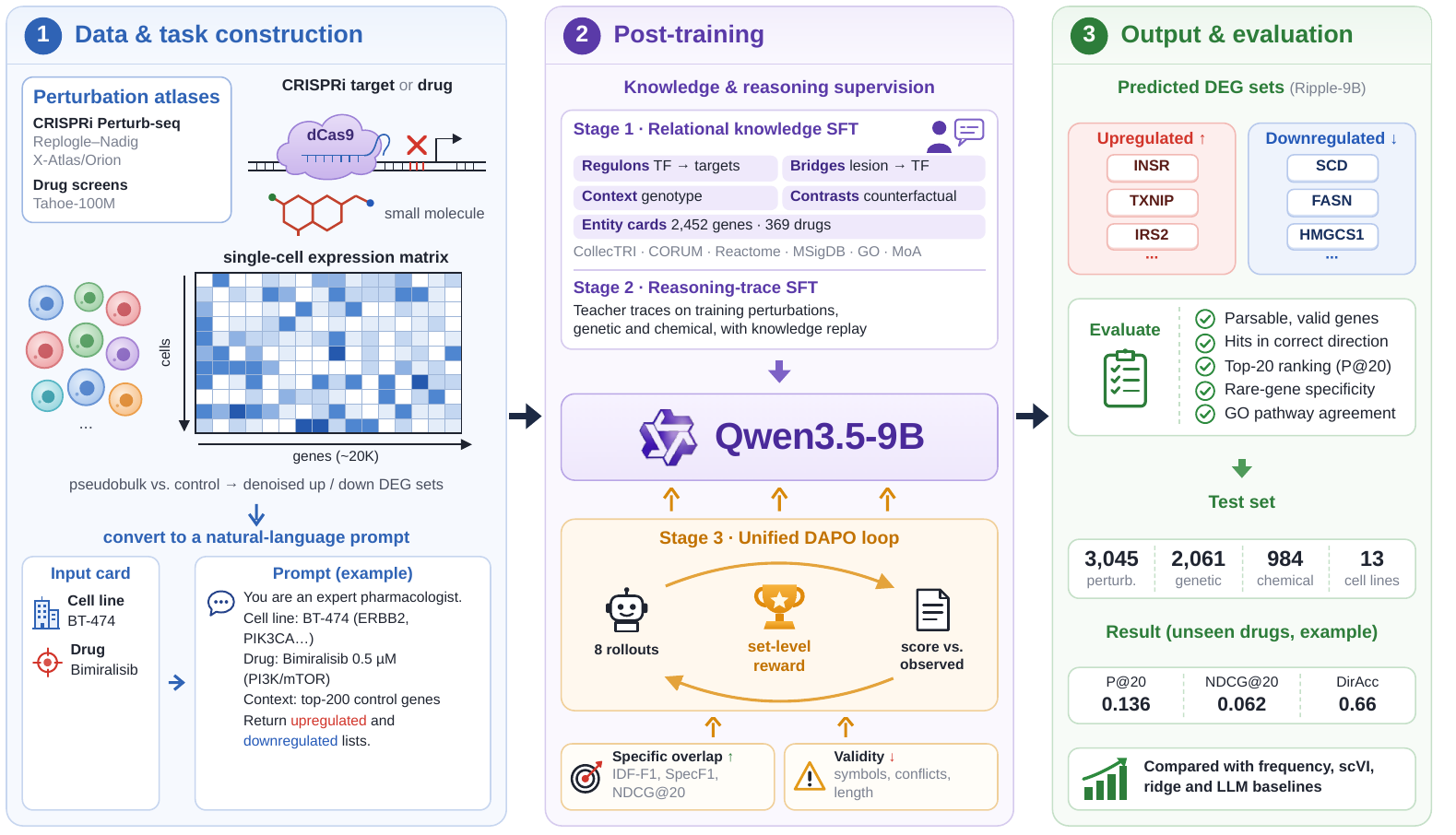}
    \caption{\textbf{Overview.} (1) Perturbation screens are reduced to denoised up/down DEG sets and turned into prompts that carry the cell line, its driver mutations, its 200 most expressed control genes, and the CRISPRi target or drug. (2) Qwen3.5-9B is fine-tuned on relational biological knowledge and on reasoning traces, then optimised with DAPO against a set-level reward. (3) The model writes ranked upregulated and downregulated lists, which are evaluated on 3{,}045 test perturbations. The example is Bimiralisib in BT-474; the result row is for the 400 unseen-drug perturbations.}
    \label{fig:overview}
\end{figure*}

We study whether the post-training recipe that improved LLMs on mathematics and code, a supervised cold start followed by reinforcement learning against a verifiable reward~\citep{shao2024deepseekmath,yu2025dapo}, transfers to perturbation response prediction. The model receives the cell line, its driver mutations, its most expressed genes, and the perturbation; it reasons inside \texttt{<think>} and then emits ranked upregulated and downregulated gene lists of its chosen length (\Cref{fig:overview}). Our contributions are:

\begin{itemize}
    \item \textbf{A natural-language formulation of perturbation responses.} Instead of asking about each candidate gene, the model generates the upregulated and downregulated DEG sets in one pass, and is evaluated on set hits, direction consistency, ranking and pathway enrichment. We apply this to both CRISPRi and drug screens and compare against frequency, generative single-cell (scVI) and prompt-aligned linear (ridge) baselines as well as open and frontier LLMs.
    \item \textbf{A knowledge-grounded post-training recipe for DEG-set generation.} Relational knowledge SFT, reasoning-trace SFT on genetic and chemical perturbations, and DAPO with a specificity-aware set reward. The resulting 9B model predicts its top-ranked genes as precisely as GPT-6.2-Astra, and ablations attribute the gains to each stage.
\end{itemize}

\section{Related Work}

\paragraph{Perturbation response prediction.} scVI~\citep{lopez2018deep}, scGen~\citep{lotfollahi2019scgen}, GEARS~\citep{roohani2024predicting}, CPA~\citep{lotfollahi2023cpa}, CellOT~\citep{bunne2023cellot} and State~\citep{adduri2025state} learn mappings from control to perturbed expression; foundation models such as Geneformer~\citep{theodoris2023transfer}, scGPT~\citep{cui2024scgpt} and scFoundation~\citep{hao2024large} supply pretrained representations. \citet{ahlmann2025deep} found that deep models rarely beat linear baselines, and Systema~\citep{vinas2025systema} attributed much of the measured performance to systematic variation shared across perturbations. We therefore include prompt-aligned, budget-matched frequency, scVI latent-shift and ridge baselines, and report results separately for seen and unseen targets and cell lines.

\paragraph{Language models for cell biology.} CellVerse evaluates LLMs across cell-biology tasks~\citep{zhang2025cellverse}, while Cell-o1~\citep{fang2025cello1} trains reasoning models with reinforcement learning for batch cell-type annotation. For perturbation prediction, a growing line of work builds on the per-gene question-answering format of PerturbQA~\citep{wu2025perturbqa}: VCWorld~\citep{wei2025vcworld} and CORE~\citep{yuan2026core} retrieve structured biological knowledge at inference, SynthPert~\citep{phillips2025synthpert} distills synthetic reasoning traces via SFT, and rbio1~\citep{istrate2025rbio1}, AROMA~\citep{wang2026aroma}, PertReasonLM~\citep{kim2026pertreason} and PertMind~\citep{tang2026pertmind} apply GRPO reinforcement learning to genetic or Tahoe-100M perturbation queries. Crucially, all of these approaches evaluate one candidate gene at a time as a classification query---scaling linearly with the candidate space and scoring each gene in isolation rather than modeling the coordinated response as a whole. A complementary single-pass family generates full gene sequences directly: Cell2Sentence, C2S-Scale and PerturbAlign generate expression-ranked cell sentences~\citep{levine2024cell2sentence,rizvi2025scaling,deng2026perturbalign}, CellDuality trains with self-supervised dual reconstruction~\citep{chen2026cellduality}, and CellGemma predicts residual DEG lists via large-scale single-cell pretraining and an expanded gene vocabulary without natural-language reasoning or RL~\citep{wang2026cellgemma}. By contrast, \method\ post-trains a standard text LLM closed-book to generate the full directional DEG sets with mechanistic reasoning in a single pass, combining relational biological knowledge with a specificity-aware set-level reward across both genetic and chemical perturbations.

\section{Task and Benchmark}
\label{sec:benchmark}

\paragraph{Task.} For a cell line $c$ and a perturbation $p$ (a CRISPRi target gene or a drug at a given dose), the model outputs an ordered upregulated list $\hat U$ and an ordered downregulated list $\hat D$ of official HGNC protein-coding symbols, with $\hat U\cap\hat D=\emptyset$. The ground truth $(U,D)$ is the set of genes measured to rise or fall relative to the control population of the same cell line. The prompt gives the cell line, its tissue and driver mutations, the 200 most expressed protein-coding genes of its control cells, and the perturbation (for drugs, also the dose, annotated targets and mechanism of action). The lists may have any length; forcing a fixed $K$ led models to pad with unreliable genes in preliminary experiments.

\paragraph{Labels.} We start from the pseudobulk differential-expression tables released by Arc Institute~\citep{arcinstitute2025pie} for Replogle--Nadig~\citep{replogle2022mapping,nadig2025transcriptome}, X-Atlas/Orion~\citep{huang2025xatlas} and Tahoe-100M~\citep{zhang2025tahoe}. A gene is a DEG if $p_{\text{adj}}<0.05$, $|\log_2\text{FC}|\ge 0.35$ (CRISPRi) or $\ge 0.50$ (drugs), its mean expression in the perturbed or control group is at least 0.25 CP10k, and the perturbation has at least 50 cells. Genes are restricted to HGNC protein-coding symbols~\citep{seal2023genenames}, the knocked-down target is removed, and genes within each direction are ranked by
\begin{equation}
    s(g,p) = \left|\log_2 \frac{\mu_{p}(g) + 0.1}{\mu_{\text{ctrl}}(g) + 0.1}\right| \cdot |U_{\text{effect}}(g,p)|,
    \label{eq:rank}
\end{equation}
which damps fold changes of near-zero counts. We keep perturbations with at least 10 DEGs (CRISPRi) or 15 DEGs (drugs, at the dose with the strongest response).

\begin{figure*}[t]
    \centering
    \includegraphics[width=\textwidth]{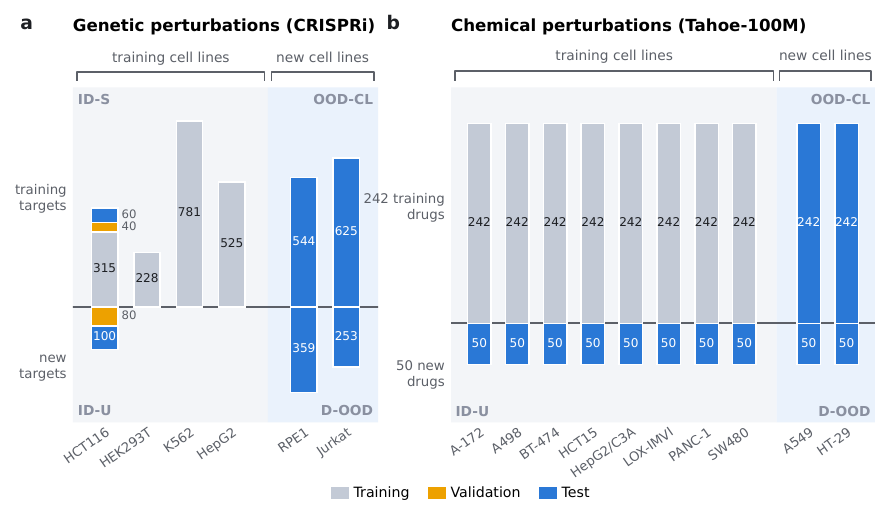}
    \caption{\textbf{Data splits.} Each bar counts the perturbations of one cell line. Bars above the axis use targets that appear in training; bars below use new targets. Shaded areas separate training cell lines from new ones, so the four corners correspond to the four groups. HCT116 holds both the validation set and the in-domain test set.}
    \label{fig:splits}
\end{figure*}

\paragraph{Splits.} Training uses 1{,}849 CRISPRi perturbations across HCT116, HEK293T, K562 and HepG2, together with 1{,}936 drug perturbations covering 242 compounds in eight cancer cell lines. The 3{,}045 test perturbations in \Cref{tab:benchmark} share no cell-line--perturbation pair with training. Depending on whether the target and the cell line appear in training, they fall into four groups shown in \Cref{fig:splits}: ID-S (In-Distribution Seen), a seen target in a training cell line; ID-U (In-Distribution Unseen), an unseen target in a training cell line; OOD-CL (Out-Of-Distribution Cell Line), a seen target in a new cell line; and D-OOD (Double Out-Of-Distribution), where both target and cell line are new. HCT116-Val is used only to monitor training; all other tracks are test data.

\begin{table}[t]
\centering
\caption{Test tracks. Targets are genes for CRISPRi screens and compounds for Tahoe-100M screens. Groups: ID-S and ID-U are seen and unseen targets in a training cell line, OOD-CL a seen target in a new cell line, and D-OOD both new.}
\label{tab:benchmark}
\small
\setlength{\tabcolsep}{5pt}
\begin{tabular}{lllrrl}
\toprule
Track & Modality & Cell lines & $N$ & Median DEGs & Groups \\
\midrule
HCT116-Val & CRISPRi & HCT116 & 120 & 34 & ID-S 40, ID-U 80 \\
HCT116-Test & CRISPRi & HCT116 & 160 & 32 & ID-S 60, ID-U 100 \\
RPE1 & CRISPRi & RPE1 & 903 & 439 & OOD-CL 544, D-OOD 359 \\
Jurkat & CRISPRi & Jurkat & 878 & 173 & OOD-CL 625, D-OOD 253 \\
Unseen drugs & Drug & 8 training lines & 400 & 710 & ID-U 400 (50 drugs) \\
Unseen cell lines & Drug & A549, HT-29 & 584 & 802 & OOD-CL 484, D-OOD 100 \\
\midrule
Total & & 13 & 3{,}045 & & \\
\bottomrule
\end{tabular}
\end{table}

\paragraph{Metrics.} Let $f_m(g)$ be the fraction of training perturbations of modality $m$ in which $g$ is a DEG. A hit requires the right gene in the right list. We report:
\begin{itemize}
    \item \textbf{Dir-IDF-F1}, a directional F1 in which every gene carries weight $w(g)=1/\log_2(2+50 f_m(g))$, so that ubiquitous responders count less;
    \item \textbf{SpecF1}, directional F1 restricted to perturbation-specific genes with low training frequency ($f_m(g)<0.1$);
    \item \textbf{P@20} and \textbf{NDCG@20} on the top 20 predictions, interleaving the two lists $(\hat u_1,\hat d_1,\hat u_2,\dots)$; NDCG uses relevance $1/\log_2(2+r)$ for a hit at true rank $r$;
    \item \textbf{DirAcc}, among predicted genes that are DEGs in either direction, the fraction placed in the correct list;
    \item \textbf{GO agreement}, the F1 between GO terms enriched in the predicted and observed sets (Fisher's exact test, BH-FDR $<0.05$, at least two genes~\citep{ashburner2000gene}), unweighted and weighted by inverse term size.
\end{itemize}
Paired comparisons use two-sided Wilcoxon signed-rank tests with Holm correction~\citep{holm1979simple}.

\section{Method}
\label{sec:method}

\method\ post-trains Qwen3.5-9B~\citep{qwen2025qwen3} in three stages (\Cref{fig:overview}). Every training example places its reasoning inside \texttt{<think>}; fine-tuning a reasoning model on bare answers teaches it to emit empty thought blocks, which it then reproduces at test time. GPT-6.2-Astra acts as the teacher for all synthetic text. No evaluation perturbation, and no evaluation label, enters any stage, and 289 test genes and 10 test drugs are left out of the knowledge corpus (Appendix~\ref{app:kd}).

\subsection{Stage 1: relational knowledge}

Predicting a response requires knowing which sensor detects a lesion, which transcription factor it activates, and which genes that factor controls. Per-gene descriptions rarely make these links explicit. We therefore build five kinds of knowledge, each synthesised by the teacher from curated records and checked against them:
\begin{itemize}
    \item \textbf{Regulons} (81): transcriptional programs such as the integrated stress response, the unfolded protein response, NRF2, NFE2L1, SREBP and p53, with their upstream genetic and chemical triggers and their target genes from CollecTRI~\citep{mueller2023collectri} and TRRUST, cross-checked against MSigDB Hallmark and Reactome;
    \item \textbf{Bridges} (104): how the failure of an organelle process or a protein complex (from CORUM and Complex Portal) reaches a sensor and a regulon, for example a mitochondrial import defect signalling through OMA1--DELE1--HRI to ATF4;
    \item \textbf{Context rules} (85): driver-mutation epistasis (e.g.\ TP53 status gating the p53 program), lineage wiring, and drug-class pharmacology;
    \item \textbf{Contrasts} (398): pairs of perturbations that share an organelle or a pathway but engage different programs, including cases where proliferation hubs should \emph{not} be predicted;
    \item \textbf{Entity cards} for 2{,}452 genes and 369 drugs, each linked to the regulons, bridges and context rules above and grounded in HGNC, GO, SMILES and mechanism-of-action annotations.
\end{itemize}
Each record is rendered into several question--reasoning--answer views (forward, reverse, boundary cases), giving 11{,}604 examples (representative samples in Appendix~\ref{app:knowledge}). We fine-tune for two epochs.

\subsection{Stage 2: reasoning traces}

Stage 2 teaches the output format and the path from perturbation to gene lists. It combines 498 CRISPRi traces written by the teacher with access to the 25 strongest observed DEGs per direction and filtered for hindsight phrasing, and 1{,}188 traces (470 CRISPRi, 718 drug) written without labels and kept when they pass format and reasoning checks. Label-free traces that hit observed DEGs are duplicated, so the final set has 1{,}267 genetic and 1{,}149 chemical examples. Another 1{,}660 Stage-1 examples are replayed to limit forgetting. We fine-tune for one epoch on the resulting 4{,}076 examples.

\subsection{Stage 3: unified DAPO}

We train one policy on all 3{,}785 training perturbations of both modalities with DAPO~\citep{yu2025dapo} in \texttt{verl}~\citep{sheng2024hybridflow}, sampling eight responses per prompt. A response that cannot be parsed receives $-0.2$. Otherwise, with modality $m$ and scale $s_{\text{gene}}=1$, $s_{\text{drug}}=3$ (drug scores are roughly three times smaller),
\begin{equation}
R = s_m\!\left(1.35\,\text{IDF-F1} + 0.9\,\text{SpecF1} + 0.35\,\text{IDF-F1}_{\uparrow} + 0.3\,\text{Dir-F1}\right) + 0.35\,\text{NDCG@20} - P,
\label{eq:reward}
\end{equation}
where $\text{IDF-F1}_{\uparrow}$ scores the upregulated list alone, which models tend to neglect. The penalty $P$ adds $0.30$ per unit share of invalid symbols, $0.40$ per unit share of genes listed in both directions, $0.20$ per unit share of duplicates, $0.10$ if a knockdown lists its own target, $0.08\max(0, 0.8-c)$ when the share $c$ of predicted genes mentioned in \texttt{<think>} falls below $0.8$, $0.15\max(0, \bar f-\tau_m)$ when the mean training frequency $\bar f$ of correct genes exceeds $\tau_{\text{gene}}=0.18$ or $\tau_{\text{drug}}=0.16$, and $0.004$ per gene beyond 36. We train for 60 steps and report the final checkpoint; no checkpoint is selected on test data.

\section{Experiments}
\label{sec:results}

\paragraph{Setup.} All LLM runs use four A100-80GB GPUs, with full hyperparameters in Appendix~\ref{app:hparams}. Each language model answers every prompt once at $T=0.6$, top-$p=0.95$ and up to 3{,}584 new tokens. At inference, \method-9B operates closed-book from the prompt alone, relying on the biological knowledge absorbed during Stage-1 fine-tuning without querying external databases. For a fair comparison on identical test-time inputs and output budgets, every non-LLM baseline uses only the structured entity and cell-line fields present in the prompt and outputs 22 genes---11 upregulated and 11 downregulated---matching \method-9B's median list length. \emph{Random} draws 11 upregulated and 11 downregulated genes uniformly from the official HGNC protein-coding gene universe. \emph{Global frequency} predicts the most frequent directional training DEGs as a perturbation-invariant screen prior. \emph{scVI-Latent} follows the scVI/scGen latent-shift paradigm~\citep{lopez2018deep,lotfollahi2019scgen}: a two-layer, 32-latent-dimension negative-binomial VAE is trained for 150 epochs strictly on the 3{,}000-gene training pseudobulk expression profiles and training controls; a centered ridge regressor maps prompt features to latent shifts $\Delta z$, and the scVI decoder maps $z_{\text{ctrl}}(c)+\widehat{\Delta z}$ back to expression space to rank genes by predicted $\log_2\text{FC}$, with zero perturbed test expression entering training or inference. \emph{Ridge} fits multi-output $L_2$ ridge regression with $\alpha=10$ and an intercept term over the full training DEG vocabulary, taking target and cell-line indicators for CRISPRi and drug, target, fine MoA, cell-line and driver-mutation fields for drugs. GPT-6.2-Astra is evaluated on four aligned subsets in \Cref{tab:astra}.

\subsection{Main results and fair baseline comparison}

\begin{table*}[t]
\centering
\caption{Results on the five test tracks (scores $\times 100$). All non-LLM baselines use strictly the inference-time prompt fields (without querying external databases at test time) and match \method-9B's median output budget ($K=22$: 11 up, 11 down); Ridge includes a standard intercept term so every method answers 100\% of perturbations. IDF: Dir-IDF-F1; Spec: SpecF1 on genes with training frequency $<0.1$; P@20: directional precision of the top-20 interleaved predictions. Bold: best overall; underlined: best language model. Zero-shot Qwen3.5-9B exhausts its budget inside \texttt{<think>} and parses on fewer than 1\% of inputs.}
\label{tab:main}
\small
\setlength{\tabcolsep}{3.2pt}
\resizebox{\textwidth}{!}{%
\begin{tabular}{lrrrrrrrrrrrrrrr}
\toprule
& \multicolumn{9}{c}{Genetic (CRISPRi)} & \multicolumn{6}{c}{Chemical (Tahoe-100M)} \\
\cmidrule(lr){2-10} \cmidrule(lr){11-16}
& \multicolumn{3}{c}{HCT116} & \multicolumn{3}{c}{RPE1} & \multicolumn{3}{c}{Jurkat} & \multicolumn{3}{c}{Unseen drugs} & \multicolumn{3}{c}{Unseen cell lines} \\
\cmidrule(lr){2-4} \cmidrule(lr){5-7} \cmidrule(lr){8-10} \cmidrule(lr){11-13} \cmidrule(lr){14-16}
Method & IDF & Spec & P@20 & IDF & Spec & P@20 & IDF & Spec & P@20 & IDF & Spec & P@20 & IDF & Spec & P@20 \\
\midrule
\multicolumn{16}{l}{\textit{Non-LLM baselines (prompt-aligned inputs, matched budget $K=22$)}} \\
Random & 0.04 & 0.01 & 0.25 & 0.08 & 0.08 & 1.82 & 0.09 & 0.11 & 0.89 & 0.10 & 0.09 & 1.93 & 0.11 & 0.11 & 2.24 \\
Global frequency & 0.88 & 0.00 & 8.56 & 2.10 & 0.00 & 43.52 & 1.09 & 0.00 & 15.65 & 1.92 & 0.00 & 52.10 & 1.43 & 0.00 & 48.91 \\
scVI-Latent & 0.95 & 0.88 & 2.94 & 1.28 & 0.20 & 19.59 & 1.42 & 0.24 & 10.21 & 1.57 & 0.15 & 36.06 & 0.98 & \textbf{0.20} & 27.50 \\
Ridge & \textbf{4.03} & \textbf{3.46} & \textbf{16.34} & \textbf{2.99} & \textbf{0.31} & \textbf{47.57} & \textbf{2.23} & \textbf{0.54} & \textbf{22.03} & \textbf{2.27} & \textbf{0.69} & \textbf{52.38} & \textbf{2.45} & 0.16 & \textbf{70.24} \\
\midrule
\multicolumn{16}{l}{\textit{Closed-book language models (no training DEG table at inference)}} \\
Qwen3-4B-Instruct & 0.56 & 0.51 & 2.95 & 0.69 & 0.10 & 10.90 & 0.66 & \underline{0.28} & 5.03 & 0.25 & 0.10 & 8.69 & 0.24 & 0.11 & 9.12 \\
Qwen3.5-9B & \textcolor{gray}{0.00} & \textcolor{gray}{0.00} & \textcolor{gray}{0.00} & \textcolor{gray}{0.00} & \textcolor{gray}{0.00} & \textcolor{gray}{0.00} & \textcolor{gray}{0.00} & \textcolor{gray}{0.00} & \textcolor{gray}{0.00} & \textcolor{gray}{0.00} & \textcolor{gray}{0.00} & \textcolor{gray}{0.00} & \textcolor{gray}{0.00} & \textcolor{gray}{0.00} & \textcolor{gray}{0.00} \\
\method-9B (SFT) & 1.18 & 0.88 & 9.52 & 1.47 & \underline{0.24} & 30.58 & 0.81 & 0.24 & 9.97 & 0.40 & 0.16 & 11.76 & 0.37 & 0.14 & 12.58 \\
\method-9B & \underline{1.65} & \underline{1.32} & \underline{10.00} & \underline{1.85} & 0.11 & \underline{34.97} & \underline{0.87} & 0.16 & \underline{10.45} & \underline{0.63} & \underline{0.19} & \underline{13.56} & \underline{0.58} & \underline{0.18} & \underline{14.06} \\
\bottomrule
\end{tabular}}
\end{table*}

\begin{table*}[t]
\centering
\caption{Results by generalization group on the test tracks (IDF-F1 / SpecF1, $\times 100$). All non-LLM baselines use inference-time prompt fields and budget $K=22$, with 100\% coverage across all groups. Bold: best overall; underlined: best language model. On double-out-of-distribution perturbations (D-OOD, where both target and cell line are new), Ridge falls back to the shared mean response and scores 0.00 on genetic and 0.01 on chemical SpecF1, whereas \method\ achieves the highest SpecF1 overall in both modalities.}
\label{tab:regimes}
\small
\setlength{\tabcolsep}{2.4pt}
\resizebox{\textwidth}{!}{%
\begin{tabular}{@{}l@{\hspace{10pt}}rr c rr c rr c rr @{\hspace{3pt}}p{4pt}@{\hspace{3pt}} rr c rr c rr@{}}
\toprule
& \multicolumn{11}{c}{Genetic (CRISPRi)} & & \multicolumn{8}{c}{Chemical (Tahoe-100M)} \\
\cmidrule(lr){2-12} \cmidrule(lr){14-21}
& \multicolumn{2}{c}{ID-S} & & \multicolumn{2}{c}{ID-U} & & \multicolumn{2}{c}{OOD-CL} & & \multicolumn{2}{c}{D-OOD} & & \multicolumn{2}{c}{ID-U} & & \multicolumn{2}{c}{OOD-CL} & & \multicolumn{2}{c}{D-OOD} \\[-2pt]
& \multicolumn{2}{c}{\scriptsize ($n=60$)} & & \multicolumn{2}{c}{\scriptsize ($n=100$)} & & \multicolumn{2}{c}{\scriptsize ($n=1{,}169$)} & & \multicolumn{2}{c}{\scriptsize ($n=612$)} & & \multicolumn{2}{c}{\scriptsize ($n=400$)} & & \multicolumn{2}{c}{\scriptsize ($n=484$)} & & \multicolumn{2}{c}{\scriptsize ($n=100$)} \\
\cmidrule(lr){2-3} \cmidrule(lr){5-6} \cmidrule(lr){8-9} \cmidrule(lr){11-12} \cmidrule(lr){14-15} \cmidrule(lr){17-18} \cmidrule(lr){20-21}
Method & IDF & Spec & & IDF & Spec & & IDF & Spec & & IDF & Spec & & IDF & Spec & & IDF & Spec & & IDF & Spec \\
\midrule
Global frequency & 1.08 & 0.00 &  & 0.75 & 0.00 &  & 1.47 & 0.00 &  & 1.86 & 0.00 &  & 1.92 & 0.00 &  & 1.42 & 0.00 &  & \textbf{1.52} & 0.00 \\
scVI-Latent & 1.12 & 0.83 &  & 0.85 & 0.91 &  & 1.31 & 0.23 &  & 1.41 & 0.20 &  & 1.57 & 0.15 &  & 1.05 & \textbf{0.21} &  & 0.62 & 0.17 \\
Ridge & \textbf{6.82} & \textbf{4.87} &  & \textbf{2.35} & \textbf{2.62} &  & \textbf{2.95} & \textbf{0.65} &  & \textbf{1.98} & 0.00 &  & \textbf{2.27} & \textbf{0.69} &  & \textbf{2.69} & 0.19 &  & 1.27 & 0.01 \\
\midrule
\method-9B (SFT) & 2.45 & 1.76 &  & 0.41 & 0.36 &  & 1.07 & \underline{0.25} &  & 1.27 & \underline{\textbf{0.22}} &  & 0.40 & 0.16 &  & 0.37 & 0.14 &  & 0.35 & 0.16 \\
\method-9B & \underline{2.83} & \underline{2.04} &  & \underline{0.94} & \underline{0.88} &  & \underline{1.24} & 0.15 &  & \underline{1.61} & 0.10 &  & \underline{0.63} & \underline{0.19} &  & \underline{0.59} & \underline{0.17} &  & \underline{0.56} & \underline{\textbf{0.20}} \\
\bottomrule
\end{tabular}}
\end{table*}

\begin{figure*}[t]
    \centering
    \includegraphics[width=\textwidth]{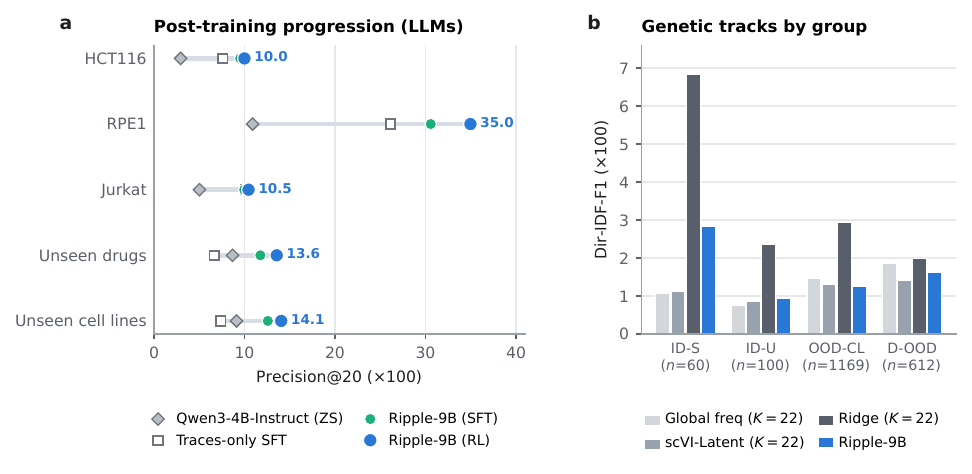}
    \caption{\textbf{Main benchmark results.} (a) Top-20 precision of language models across the five full test tracks, showing monotonic gains across post-training stages. (b) Dir-IDF-F1 on the genetic tracks by generalization group for inference-aligned, budget-matched baselines ($K=22$) and \method-9B, all at 100\% coverage. On D-OOD, where both target and cell line are new, Ridge falls back to the shared mean response and scores 0.00 on SpecF1 (\Cref{tab:regimes}).}
    \label{fig:landscape}
\end{figure*}

\Cref{tab:main}, \Cref{tab:regimes} and \Cref{fig:landscape} summarize the results across all five test tracks and seven generalization groups. Zero-shot Qwen3.5-9B spends its token budget inside \texttt{<think>} and almost never returns a valid JSON answer, whereas Qwen3-4B-Instruct parses reliably but recovers few DEGs. Three-stage post-training lifts \method-9B substantially across both modalities, with statistically significant gains over its SFT checkpoint on IDF-F1 for RPE1, Jurkat and both drug tracks, and on Dir-F1 for HCT116 (Holm-adjusted $p$ from $0.037$ down to $4\times10^{-35}$).

Against the inference-aligned, budget-matched non-LLM baselines, \method-9B shows clear strengths alongside a clean regime split:
\begin{itemize}
    \item \textbf{Against scVI-Latent.} \method-9B beats scVI-Latent on P@20 across all four genetic tracks---for example 10.00 vs.\ 2.94 on HCT116-Test and 34.97 vs.\ 19.59 on RPE1---and achieves higher directional accuracy on every genetic track, ranging from 78.1\% to 94.5\% against 52.6\% to 82.2\%. It also leads scVI-Latent in IDF-F1 on HCT116, RPE1 and genetic D-OOD, and in SpecF1 on HCT116 and unseen drugs. Without perturbed test cells, latent VAE shifts struggle to recover specific genetic perturbation effects, whereas parametric biological knowledge transfers directly.
    \item \textbf{Against Global frequency and Ridge.} On HCT116, \method-9B outperforms Global frequency across every metric, and beats Global frequency on SpecF1 on every track. Directly fitting all 3{,}785 full ranked training DEG tables over the complete vocabulary gives Ridge higher aggregate overlap across seen targets and background-heavy screens: on Tahoe-100M drugs, even perturbation-invariant Global frequency reaches 52.10 P@20 with zero SpecF1. Fitting over the full vocabulary also allows Ridge's cell-line indicators to capture cell-line-specific background DEGs whose pooled cross-line frequency falls below 0.1, boosting its SpecF1 on training cell lines. By contrast, \method-9B never sees ground-truth drug DEGs during SFT, receives only scalar RL rewards over 60 steps, and is penalized against frequent hubs. Once both target and cell line are new in D-OOD, Ridge loses target and cell-line lookup and falls back via its intercept toward the shared background mean---scoring 0.00 SpecF1 on genetic D-OOD and 0.01 on chemical D-OOD---whereas \method-9B continues to recover perturbation-specific genes, reaching 0.10 on genetic D-OOD with its SFT checkpoint highest overall at 0.22 and achieving the highest overall SpecF1 of 0.20 on chemical D-OOD in \Cref{tab:regimes}, while also edging out Ridge on SpecF1 across unseen-cell-line drugs.
\end{itemize}

\subsection{Comparison with the teacher}

\begin{table*}[t]
\centering
\caption{Paired comparison with GPT-6.2-Astra on identical perturbations (scores $\times 100$). $^{\ast}$: \method-9B differs from GPT-6.2-Astra at Holm-adjusted $p<0.05$ (two-sided Wilcoxon signed-rank); in all such cases GPT-6.2-Astra is higher. The last row gives mean predicted list size (GPT-6.2-Astra / \method-9B).}
\label{tab:astra}
\small
\setlength{\tabcolsep}{2.6pt}
\resizebox{\textwidth}{!}{%
\begin{tabular}{lrrrrrrrrrrrrrrrr}
\toprule
& \multicolumn{4}{c}{HCT116-Val ($n=120$)} & \multicolumn{4}{c}{HCT116-Test ($n=160$)} & \multicolumn{4}{c}{RPE1 ($n=60$)} & \multicolumn{4}{c}{Unseen drugs ($n=60$)} \\
\cmidrule(lr){2-5} \cmidrule(lr){6-9} \cmidrule(lr){10-13} \cmidrule(lr){14-17}
Model & IDF & Spec & P@20 & NDCG & IDF & Spec & P@20 & NDCG & IDF & Spec & P@20 & NDCG & IDF & Spec & P@20 & NDCG \\
\midrule
GPT-6.2-Astra & 3.33 & 3.09 & 13.59 & 11.07 & 2.86 & 2.30 & 10.01 & 7.11 & 4.00 & 1.01 & 17.53 & 8.72 & 0.66 & 0.17 & 13.42 & 5.35 \\
\method-9B (SFT) & 1.94 & 1.63 & 11.99 & 8.31 & 1.18 & 0.88 & 9.52 & 5.22 & 1.92 & 0.58 & 16.19 & 6.08 & 0.40 & 0.16 & 11.74 & 4.35 \\
\method-9B & 2.51$^{\ast}$ & 2.19$^{\ast}$ & 14.02 & 10.34 & 1.65$^{\ast}$ & 1.32 & 10.00 & 6.47 & 2.40$^{\ast}$ & 0.16$^{\ast}$ & 16.31 & 7.88 & 0.57 & 0.18 & 12.74 & 4.55 \\
\midrule
Mean list size & \multicolumn{4}{c}{23.3 / 22.0} & \multicolumn{4}{c}{21.5 / 21.8} & \multicolumn{4}{c}{28.1 / 22.3} & \multicolumn{4}{c}{27.2 / 24.1} \\
\bottomrule
\end{tabular}}
\end{table*}

\method-9B is a 9B student of GPT-6.2-Astra. On identical perturbations in \Cref{tab:astra}, the two match in top-20 precision on HCT116 and on unseen drugs with no significant difference. On unseen drugs, the student and frontier teacher are statistically indistinguishable across every metric, with \method-9B slightly higher in rare-gene precision at 5.1\% vs.\ 3.2\% and in directional accuracy at 66.2\% vs.\ 62.5\%. On genetic knockdowns, the teacher recovers more of the full DEG set, achieving higher IDF-F1 on HCT116 and RPE1 while also emitting longer lists on RPE1 at 28.1 vs.\ 22.3 genes.

\subsection{What each stage contributes}

\begin{table*}[t]
\centering
\caption{Ablation of the training data and reward (scores $\times 100$). All variants start from Qwen3.5-9B; RL variants report their final step-60 checkpoint. $|\hat{Y}|$ and direction accuracy (DirAcc: fraction of overlapping genes placed in the correct direction) are averaged over the four tracks. The card variant (b, d) is our earlier pipeline: per-entity knowledge cards, gene-only reasoning traces, and a reward built from set overlap and top-20 precision.}
\label{tab:ablation}
\small
\setlength{\tabcolsep}{3.8pt}
\resizebox{\textwidth}{!}{%
\begin{tabular}{llrrrrrrrrrr}
\toprule
& & \multicolumn{2}{c}{HCT116} & \multicolumn{2}{c}{RPE1} & \multicolumn{2}{c}{Unseen drugs} & \multicolumn{2}{c}{Unseen CL} & & \\
\cmidrule(lr){3-4} \cmidrule(lr){5-6} \cmidrule(lr){7-8} \cmidrule(lr){9-10}
& Training & P@20 & IDF & P@20 & IDF & P@20 & IDF & P@20 & IDF & $|\hat{Y}|$ & DirAcc \\
\midrule
(a) & Perturbation traces only & 7.61 & 1.14 & 26.14 & 1.54 & 6.65 & 0.31 & 7.39 & 0.29 & 23.0 & 63.2 \\
(b) & Entity cards + traces & 5.90 & 1.10 & 25.91 & 1.66 & 6.62 & 0.26 & 7.19 & 0.26 & 22.4 & 61.1 \\
(c) & Relational knowledge + dual-modality traces & 9.52 & 1.18 & 30.58 & 1.47 & 11.76 & 0.40 & 12.58 & 0.37 & 17.4 & 70.6 \\
\midrule
(d) & (b) + DAPO, set-overlap reward & 9.72 & 2.50 & 34.55 & 3.12 & 9.46 & 0.61 & 9.32 & 0.52 & 36.7 & 66.2 \\
(e) & (c) + DAPO, specificity-aware reward & 10.00 & 1.65 & 34.97 & 1.85 & 13.56 & 0.63 & 14.06 & 0.58 & 23.4 & 74.9 \\
\bottomrule
\end{tabular}}
\end{table*}

\begin{figure}[t]
    \centering
    \includegraphics[width=0.82\textwidth]{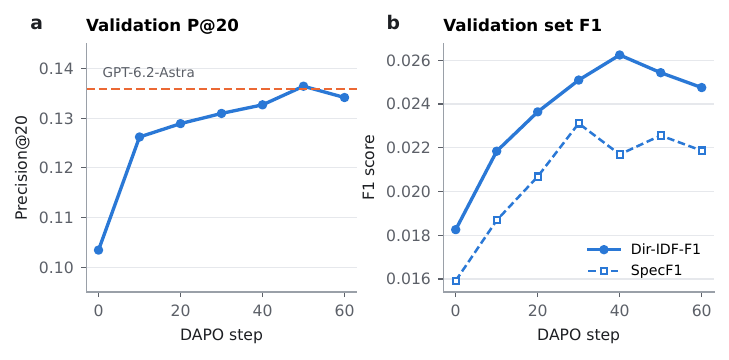}
    \caption{\textbf{DAPO training dynamics on HCT116-Val.} Step 0 is the Stage-2 model. (a) Top-20 precision relative to GPT-6.2-Astra. (b) Dir-IDF-F1 and SpecF1 across training steps.}
    \label{fig:training}
\end{figure}

\Cref{tab:ablation} compares \method\ with traces-only fine-tuning and with the card variant, an earlier pipeline using per-entity knowledge cards, gene-only reasoning traces, and a set-overlap reward.

\paragraph{Knowledge must be relational.} Entity cards alone fail to improve over traces-only fine-tuning on any track. Switching to relational knowledge with dual-modality traces raises P@20 sharply across both modalities---from 5.9 to 9.5 on HCT116, from 25.9 to 30.6 on RPE1, and by roughly 75\% on both drug tracks. Because these two runs change both the knowledge corpus and the trace pool, the drug gain coincides with adding chemical traces. Crucially, the benefit is not mere entity memorization: across the 80 unseen-drug perturbations whose compounds are absent from the knowledge corpus, P@20 rises from 6.2 with traces-only SFT to 9.4 after relational SFT and 12.5 after RL, as detailed in Appendix~\Cref{tab:kdcontrol}.

\paragraph{The reward shapes what RL learns.} Both RL variants raise IDF-F1, but through very different behaviours. The set-overlap reward lengthens predictions to 37 genes, boosting recall on large RPE1 responses at the expense of 66\% direction accuracy and heavy background-hub repetition---emitting \texttt{S100A6} in 86\% of HCT116 predictions and \texttt{CENPF} in 97\% of RPE1 predictions. The specificity-aware reward keeps lists compact at 23 genes, raises direction accuracy to 74.9\%, and yields the highest P@20 on every track, though proliferation hubs such as \texttt{RRM2} and \texttt{TYMS} still appear in roughly 90\% of genetic predictions. Validation curves in \Cref{fig:training} show P@20 climbing from 10.3 to 13.4 over 60 steps while IDF-F1 peaks around step 40; step 40 and step 60 differ by at most 0.3 points on any test track in Appendix~\Cref{tab:steps}.

\subsection{Pathway-level agreement}

\begin{table}[t]
\centering
\caption{Pathway-level agreement among language models (GO over-representation, BH-FDR $<0.05$; scores $\times 100$). GO-F1 compares enriched terms of predicted and observed DEG sets; wF1 weights terms by inverse size. Perturbations per track: HCT116-Val 120, HCT116-Test 160, RPE1 120, Unseen drugs 150. $^{\dagger}$: GPT-6.2-Astra was queried on a 60-perturbation subset of this track.}
\label{tab:go}
\small
\setlength{\tabcolsep}{6pt}
\begin{tabular}{lrrrrrrrr}
\toprule
& \multicolumn{2}{c}{HCT116-Val} & \multicolumn{2}{c}{HCT116-Test} & \multicolumn{2}{c}{RPE1} & \multicolumn{2}{c}{Unseen drugs} \\
\cmidrule(lr){2-3} \cmidrule(lr){4-5} \cmidrule(lr){6-7} \cmidrule(lr){8-9}
Model & F1 & wF1 & F1 & wF1 & F1 & wF1 & F1 & wF1 \\
\midrule
Card variant (d) & 5.8 & 7.6 & 5.0 & 6.0 & 12.5 & 18.4 & 5.5 & 5.9 \\
\method-9B (SFT) & 6.2 & 7.9 & 4.3 & 5.1 & 11.4 & 16.3 & 4.0 & 4.2 \\
\method-9B & 6.9 & 8.7 & 4.8 & 5.6 & \textbf{16.6} & \textbf{22.9} & \textbf{5.9} & \textbf{6.2} \\
GPT-6.2-Astra & \textbf{8.4} & \textbf{11.2} & \textbf{6.6} & \textbf{8.3} & 14.2$^{\dagger}$ & 19.3$^{\dagger}$ & 5.5$^{\dagger}$ & 5.5$^{\dagger}$ \\
\bottomrule
\end{tabular}
\end{table}

GO enrichment tests whether predicted genes recover the right biological processes even when individual symbols differ, as reported in \Cref{tab:go}. \method-9B improves over its SFT checkpoint on all four tracks and outperforms the card variant on three. GPT-6.2-Astra achieves the highest pathway agreement on HCT116, whereas on RPE1 and unseen drugs \method-9B scores above the teacher's 60-perturbation subsets; because those subsets differ from the full tracks, the latter comparison is not paired.

\subsection{Case studies}

\begin{casebox}{Two predictions of \method-9B}
\footnotesize
\textbf{BT-474, Bimiralisib 0.5\,\textmu M} (P@20 = 0.60). \textit{``Bimiralisib inhibits class I PI3K catalytic activity and mTOR \ldots\ Reduced mTORC1 signaling should lower SREBP output \ldots\ SCD, FASN, ACACA and ACLY report reduced fatty-acid synthesis \ldots\ FOXO activation should induce the feedback inhibitor IRS2, the feedback regulator INSR \ldots''} Correct downregulated genes include \texttt{SCD, FASN, ACLY, SREBF1, HMGCS1, HMGCR, LDLR, ELOVL6, ELOVL5, FADS2, CCND1}; upregulated: \texttt{INSR, TXNIP}.\\[4pt]
\textbf{HCT116, CRISPRi of SAMM50} (P@20 = 0.80). \textit{``SAMM50 \ldots\ helps assemble the SAM complex \ldots\ mitochondrial stress can activate OMA1--DELE1 signaling to HRI, leading to eIF2$\alpha$ phosphorylation and preferential translation of ATF4 \ldots\ The wild-type TP53 background permits a checkpoint response, but the immediate lesion is mitochondrial rather than genotoxic, so a dominant p53 transcriptional program is not assumed.''} Correct upregulated: \texttt{DDIT3, SLC38A2, SLC7A11, PSAT1, PHGDH, PPP1R15A, TRIB3, DDIT4, CHAC1}. The same trace also predicts a proteotoxic chaperone response (\texttt{HSPA1B, HSPH1, HSPB1} up), whereas these genes are observed to fall.
\end{casebox}

Both traces follow a lesion through a sensor to a regulon, the structure that Stage 1 teaches, and both rule out programs that the genotype would otherwise suggest. The SAMM50 case also shows a typical error: a plausible secondary program predicted in the wrong direction.

\section{Limitations}

When targets or cell lines appear in training, or when responses are dominated by shared assay background, as in Tahoe-100M drug screens, direct supervised ridge regression on the training DEG matrix still achieves higher aggregate set overlap than closed-book language-model generation. \method-9B also transfers weakly to distant hematopoietic lineages such as suspension Jurkat T cells, where training coverage is sparse, and its genetic predictions still retain some proliferation-hub bias toward \texttt{RRM2} and \texttt{TYMS}. All synthetic text comes from a single teacher, GPT-6.2-Astra, which is also our frontier reference, and 498 genetic reasoning traces were written with access to the top-25 observed DEGs. Stage 1 and Stage 2 changes are evaluated together rather than factorially. Finally, labels depend on pseudobulk differential-expression thresholds from single screens.

\section{Conclusion}

We posed perturbation response prediction as the single-pass generation of directional DEG sets with mechanistic reasoning and evaluated it on 3{,}045 genetic and chemical perturbations across 13 cell lines. The supervised cold-start and verifiable-reward post-training recipe transfers effectively to this setting: relational knowledge, dual-modality reasoning traces and a specificity-aware DAPO reward bring a 9B open-weight model to the top-20 precision of its frontier closed-source teacher. Under prompt-aligned, budget-matched comparisons with 100\% coverage across all baselines, \method-9B outperforms an scVI latent-shift model on genetic top-20 precision and complements supervised ridge regression by recovering perturbation-specific genes when both target and cell line are new---where linear models fall back to the shared background mean---while accompanying every prediction with an inspectable biological mechanism. Looking ahead, further scaling---through richer biological knowledge injection and larger-scale reinforcement learning---offers a natural next step. Applying this post-training recipe to larger base models with broader biological world knowledge may also unlock stronger reinforcement learning gains.

\bibliographystyle{plainnat}
\bibliography{references}

\appendix

\section{Training and Inference Details}
\label{app:hparams}

Stage 1 trains Qwen3.5-9B with PyTorch FSDP in BF16 for two epochs (726 steps, global batch 32, peak learning rate $1.5\times10^{-5}$, cosine decay, 5\% warm-up). Stage 2 trains for one epoch (255 steps, global batch 16, peak learning rate $10^{-5}$). Sequences are padded to the longest example, so no example is truncated. Stage 3 runs DAPO for 60 steps with 32 prompts per step, eight rollouts per prompt at temperature 1.0, PPO mini-batch 16, actor learning rate $10^{-6}$, clip range $[0.8, 1.28]$, token-mean loss aggregation, KL loss coefficient 0.015, maximum prompt length 2{,}048 and maximum response length 1{,}536 tokens. Online validation runs every 10 steps on HCT116-Val and on 60 unseen-drug perturbations; the latter are part of the test track and are used only for monitoring. Evaluation uses vLLM with a 6{,}144-token context.

The system prompt asks the model to reason about the target or compound, the cell-line genotype, and the downstream transcriptional programs, then to end with a single JSON object \texttt{\{"upregulated": [...], "downregulated": [...]\}} of HGNC symbols ordered by expected $|\log_2\text{FC}|$. No retrieval or tools are used at inference.

\clearpage
\section{Additional Results}
\label{app:kd}

\begin{table}[h]
\centering
\caption{Precision@20 ($\times 100$) on targets covered by the knowledge corpus versus targets held out from it. Counts are covered / held out.}
\label{tab:kdcontrol}
\small
\setlength{\tabcolsep}{3.5pt}
\begin{tabular}{lrrrrrr}
\toprule
& \multicolumn{2}{c}{RPE1 (706 / 197)} & \multicolumn{2}{c}{Jurkat (751 / 127)} & \multicolumn{2}{c}{Unseen drugs (320 / 80)} \\
& covered & held out & covered & held out & covered & held out \\
\midrule
Traces only (a) & 28.41 & 18.02 & 10.53 & 8.12 & 6.77 & 6.19 \\
\method-9B (SFT) & 33.36 & 20.59 & 10.30 & 8.00 & 12.35 & 9.38 \\
\method-9B & 38.50 & 22.28 & 10.70 & 9.01 & 13.83 & 12.49 \\
\bottomrule
\end{tabular}
\end{table}

\begin{table}[h]
\centering
\caption{Step-40 versus final step-60 checkpoint of \method-9B (scores $\times 100$, step 40 / step 60). The last column gives the smallest Holm-adjusted $p$ over the six paired metrics.}
\label{tab:steps}
\small
\setlength{\tabcolsep}{4pt}
\begin{tabular}{lrrrrr}
\toprule
Track & IDF & Spec & P@20 & NDCG@20 & min $p_{\text{Holm}}$ \\
\midrule
HCT116-Val & 2.41 / 2.51 & 1.98 / 2.19 & 13.12 / 14.02 & 9.50 / 10.34 & 0.53 \\
HCT116-Test & 1.83 / 1.65 & 1.59 / 1.32 & 10.13 / 10.00 & 6.54 / 6.47 & 0.42 \\
RPE1 & 1.78 / 1.85 & 0.10 / 0.11 & 34.88 / 34.97 & 14.97 / 14.92 & 0.01 \\
Jurkat & 0.84 / 0.87 & 0.10 / 0.16 & 10.52 / 10.45 & 3.96 / 3.83 & 0.01 \\
Unseen drugs & 0.61 / 0.63 & 0.19 / 0.19 & 13.60 / 13.56 & 6.46 / 6.22 & 0.92 \\
Unseen CL & 0.58 / 0.58 & 0.18 / 0.18 & 14.11 / 14.06 & 5.82 / 5.74 & 0.50 \\
\bottomrule
\end{tabular}
\end{table}

\begin{table}[h]
\centering
\caption{Decoding stability of \method-9B (scores $\times 100$; mean $\pm$ s.d.\ over three sampling seeds).}
\label{tab:stability}
\small
\begin{tabular}{llrrrr}
\toprule
Track & Decoding & IDF & Spec & P@20 & NDCG@20 \\
\midrule
HCT116-Test & $T{=}0.6$, 3 seeds & 1.76 $\pm$ 0.17 & 1.40 $\pm$ 0.13 & 10.39 $\pm$ 0.45 & 6.62 $\pm$ 0.43 \\
 & greedy & 1.99 & 1.48 & 9.80 & 6.38 \\
Unseen drugs & $T{=}0.6$, 3 seeds & 0.63 $\pm$ 0.01 & 0.20 $\pm$ 0.00 & 13.33 $\pm$ 0.22 & 6.12 $\pm$ 0.16 \\
 & greedy & 0.64 & 0.20 & 13.55 & 6.08 \\
\bottomrule
\end{tabular}
\end{table}

\clearpage
\section{Representative Stage-1 Relational Knowledge Examples}
\label{app:knowledge}

Below are four verbatim examples (lightly abridged inside \texttt{<think>} for space) drawn from the 11{,}604 Stage-1 relational knowledge training pairs, illustrating each core category: a transcriptional regulon, an organelle-to-sensor causal bridge, a genotype epistasis rule, and an anti-hub specificity contrast.

\begin{casebox}{Stage-1 training examples: Regulon and Bridge}
\footnotesize
\textbf{1. Regulon (\texttt{REG\_ATF4\_ISR}, forward view).}\\[2pt]
\textbf{User:} \textit{Detail the canonical transcriptional regulon `Integrated stress response: eIF2$\alpha$ phosphorylation and selective ATF4 translation': specify its master regulators, causal signaling chain, directional HGNC marker genes, and genotype/lineage gating.}\\[2pt]
\textbf{Assistant (\texttt{<think>}):} Activated stress kinases phosphorylate \texttt{EIF2S1}, inhibiting eIF2B-mediated nucleotide exchange and reducing translation initiation \ldots\ increasing \texttt{ATF4} synthesis despite lower bulk translation. \texttt{ATF4} directly activates \texttt{ASNS} and \texttt{DDIT3}; \texttt{ATF4} and \texttt{DDIT3} cooperate at \texttt{TRIB3}, while \texttt{PPP1R15A} promotes \texttt{EIF2S1} dephosphorylation and recovery \ldots\ Boundary check: \texttt{ASNS} and \texttt{TRIB3} induction without an ER chaperone module is compatible with a non-ER trigger; \texttt{HSPA5} alone does not establish the ISR.\\[2pt]
\textbf{Answer:} Master regulators/sensors: \texttt{EIF2AK4, EIF2AK1, EIF2AK3, ATF4, DDIT3}. Canonical UP: \texttt{ASNS, TRIB3, DDIT3, PPP1R15A, ATF3, CHAC1, SLC7A11, DDIT4, FGF21, MAP1LC3B, TNFRSF10B}. Canonical DOWN: \texttt{PPARGC1A, CREB1, IRF7, SCG2, SIRT2, CCNA2, IL18}. Gating: heme limitation engages \texttt{EIF2AK1} in erythroid precursors; \texttt{FGF21} is most informative in metabolically competent liver or muscle.\\[6pt]
\textbf{2. Bridge (\texttt{BR\_OXPHOS\_CIII\_CIV}, forward view).}\\[2pt]
\textbf{User:} \textit{Trace the complete causal bridge from loss-of-function of `Respiratory complex III ubiquinol oxidation and complex IV terminal oxygen reduction' through immediate biochemical failure, subcellular sensor, master transcription factor, and canonical HGNC transcriptional readout.}\\[2pt]
\textbf{Assistant (\texttt{<think>}):} Complex III failure blocks electron transfer from ubiquinol to cytochrome~$c$, whereas complex IV failure blocks oxidation of reduced cytochrome~$c$ \ldots\ When the lesion destabilizes inner-membrane energetics or proteostasis sufficiently to activate \texttt{OMA1}, cleaved \texttt{DELE1} accumulates in the cytosol and stimulates \texttt{EIF2AK1}. \texttt{EIF2AK1} phosphorylates \texttt{EIF2S1}, favoring \texttt{ATF4} translation and induction of amino-acid metabolism and ISR feedback genes.\\[2pt]
\textbf{Answer:} Core subunits: \texttt{MT-CYB, UQCRFS1, CYC1, UQCRC1, UQCRC2, MT-CO1, MT-CO2, MT-CO3, COX4I1, COX5A}. Sensor \& TF bridge: \texttt{OMA1} $\to$ cleaved \texttt{DELE1} $\to$ \texttt{EIF2AK1} $\to$ \texttt{EIF2S1} $\to$ \texttt{ATF4}. Activated regulon: ATF4/ISR. Canonical markers: UP \texttt{[ASNS, PHGDH, PSAT1, SHMT2, DDIT3, ATF3, TRIB3, PPP1R15A]}.
\end{casebox}

\begin{casebox}{Stage-1 training examples: Context rule and Anti-hub contrast}
\footnotesize
\textbf{3. Context rule (\texttt{EPI\_TP53\_WT\_VS\_LOF}, genotype epistasis).}\\[2pt]
\textbf{User:} \textit{Explain how `TP53 competence gates the inducible p53 regulon, not every stress checkpoint' shapes cellular transcriptional responses to genetic or chemical perturbations, including exact gating rules and marker genes.}\\[2pt]
\textbf{Assistant (\texttt{<think>}):} DNA damage stabilizes wild-type p53 through \texttt{ATM--CHEK2} or \texttt{ATR--CHEK1}; \texttt{MDM2} antagonism stabilizes it without DNA damage. Biallelic \texttt{TP53} loss removes p53-dependent transactivation \ldots\ If functional p53 is activated, expect coordinated induction of \texttt{CDKN1A, MDM2} and \texttt{BTG2}, often with \texttt{GDF15, FDXR} and \texttt{SESN1}. If p53 function is lost, this coordinated response is blunted, whereas \texttt{ATF3} and \texttt{GADD45A} can respond independently and ISR signaling can still induce \texttt{DDIT3}.\\[2pt]
\textbf{Answer:} Signature UP markers (wild-type p53 active): \texttt{CDKN1A, MDM2, BTG2, GDF15, FDXR, SESN1, BBC3}. Calibration: \texttt{CDKN1A} induction supports cytostasis; neither \texttt{CDKN1A} nor \texttt{BBC3} alone establishes apoptosis, and \texttt{CHEK1}-mediated G2 arrest does not require a p53 transcriptional response.\\[6pt]
\textbf{4. Contrast (\texttt{CON\_0191}, anti-hub specificity).}\\[2pt]
\textbf{User:} \textit{Which RNA changes distinguish ribotoxic signaling during elongation blockade from RXR--LXR activation, and which responses need not accompany inhibition of protein synthesis?}\\[2pt]
\textbf{Assistant (\texttt{<think>}):} Stalled or collided ribosomes activate \texttt{MAP3K20}-dependent p38/JNK signaling, driving immediate-early \texttt{FOS, JUN} and \texttt{EGR1} RNA upward even as protein synthesis falls; loss of labile \texttt{MCL1} protein does not imply its transcript decreased. By contrast, ligand-activated LXR--RXR induces \texttt{ABCA1} and \texttt{ABCG1} (and \texttt{SREBF1, FASN, SCD} in lipogenic contexts). Neither perturbation requires a generic reciprocal down module; \texttt{CDKN1A} induction and \texttt{CCNB1} repression do not resolve the two mechanisms.\\[2pt]
\textbf{Answer:} Ribotoxic signaling: \texttt{FOS, JUN, EGR1} up; \texttt{MCL1} protein loss $\neq$ RNA loss. LXR--RXR: \texttt{ABCA1, ABCG1} (and lipogenic \texttt{SREBF1, FASN, SCD}) up. No obligatory RNA-down module or generic p53/mitotic hub signature on either side.
\end{casebox}

\end{document}